\documentclass[twocolumn,amsmath,amssymb]{revtex4}
\usepackage{amsfonts}
\usepackage[usenames]{color}

\newcommand{\be}{\begin{equation}}
\newcommand{\ee}{\end{equation}}
\newcommand{\bea}{\begin{eqnarray}}
\newcommand{\eea}{\end{eqnarray}}

\begin{document}
\title{Quantum stress of an axion fluid}
\author{Jai-chan Hwang${}^{1}$, Donghui Jeong${}^{2, 3}$, Hyerim Noh${}^{4}$}
\address{${}^{1}$Particle Theory and Cosmology Group, 
         Center for Theoretical Physics of the Universe, Institute for Basic Science (IBS), Daejeon, 34051, Republic of Korea
         \\
         ${}^{2}$Department of Astronomy and Astrophysics and Institute for Gravitation and the Cosmos, The Pennsylvania State University, University Park, PA 16802, USA
         \\
         ${}^{3}$School of Physics, Korea Institute for Advanced Study (KIAS), 85 Hoegiro, Dongdaemun-gu, Seoul, 02455, Republic of Korea
         \\
         ${}^{4}$Theoretical Astrophysics Group, Korea Astronomy and Space Science Institute, Daejeon, Republic of Korea
         }


\begin{abstract}

We present a post-Newtonian fluid formulation of the axion field during its coherently oscillating phase in a cosmological context. We identify the pressure and anisotropic stress of the axion fluid. These quantum stresses give rise to a Jeans scale in gravitational instability, while the oscillating pressure drives oscillations in the gravitational potential. 

\end{abstract}

\maketitle

%
%
%
\section{Introduction}
                                   \label{sec:Introduction}

Because of its extremely small mass, the ultralight axion exhibits macroscopic quantum stress, both isotropic and anisotropic, leading to a quantum Jeans length on galactic scales \cite{Madelung-1927, Khlopov-1985, Bianchi-1990, Sikivie-2009, Hwang-2009}, and may produce potentially observable oscillations in the gravitational potential due to its oscillating pressure \cite{Khmelnitsky-Rubakov-2014}. On scales larger than the quantum Jeans scale, the axion behaves as cold dark matter (CDM) \cite{Preskill-1983, Abbott-1983, Dine-1983, Khlopov-1985, Bianchi-1990, Sikivie-2009, Hwang-2009, Widrow-1993, Schive-2014, Noh-Hwang-Park-2017}. On scales smaller than the quantum Jeans scale, ultralight axions behave as fuzzy dark matter \cite{Hu-Barkana-Gruzinov-2000, Marsh-2016, Niemeyer-2020, Ferreira-2020, Hui-2021}. The gravitational potential oscillates on all scales at twice the Compton frequency. Whether these effects can leave observable signatures remains an important open question in axion cosmology \cite{Widrow-1993, Schive-2014, Khmelnitsky-Rubakov-2014}.

The quantum Jeans scale and gravitational potential oscillation are non-Newtonian effects, although they arise in the nonrelativistic regime \cite{Madelung-1927, Khlopov-1985, Bianchi-1990, Sikivie-2009, Hwang-2009, Khmelnitsky-Rubakov-2014}. In \cite{Hwang-Noh-axion-PN} we studied the first-order post-Newtonian (1PN) corrections to axion cosmology, and derived the 1PN corrections to the quantum Jeans scale and gravitational instability. We considered the axion as a coherently oscillating massive scalar field with an oscillation frequency equal to the Compton frequency, and time-averaged the axion fluid quantities.

Here, we derive the oscillation of gravitational potential using the PN approximation without time-averaging the fluid quantities. Previously we derived this effect using linear perturbation theory \cite{Hwang-Noh-2022-oscillation} and the weak-gravity limit while retaining nonlinear matter and field fluctuations \cite{PTA-2024}. We show that although the effect appears at Newtonian (0PN) order, it originates from the 1PN correction to the relativistic Poisson equation and is therefore a purely relativistic effect. The quantum-Jeans scale at 1PN order is also derived using the time-average.

In Sec.\ \ref{sec:MSF} we explain why the axion has anisotropic stress, even though the scalar field is often considered to have vanishing anisotropic stress. In Sec.\ \ref{sec:MSF-PN} we consider the axion as a coherently oscillating scalar field up to 1PN order in a cosmological context. We present the axion fluid quantities without time-averaging, the equation of motion, and Einstein's equation without imposing a temporal gauge condition. In Sec.\ \ref{sec:application} we clarify the nature of stress terms in axion hydrodynamics, study gravitational instability with the quantum Jeans scale induced up to 1PN order in a naturally gauge-invariant manner, and derive the gravitational potential oscillation equation using the PN approximation in transverse-shear gauge. Section \ref{sec:Discussion} presents our discussion.

%
%
%
\section{Scalar field vs. axion}
                                   \label{sec:MSF}

The energy-momentum tensor and equation of motion of the scalar field $\phi$ with a potential $V(\phi)$ are
\bea
   & & T_{ab}
       = \phi_{,a} \phi_{,b}
       - \Big( {1 \over 2} \phi^{;c} \phi_{,c} + V
       \Big) g_{ab},\
   \label{Tab-MSF} \\
   & & \Box \phi = V_{,\phi}.
   \label{EOM-MSF}
\eea
Indices $a, b, ...$ run over spacetime and $i, j, ...$ over space. The energy-momentum tensor can be decomposed into fluid quantities with respect to a timelike four-vector $u_a$ as \cite{Ellis-1971}
\bea
   T_{ab}
       = \mu u_a u_b
       + p \left( g_{ab} + u_a u_b \right)
       + q_a u_b + q_b u_a + \pi_{ab},
   \label{Tab-fluid}
\eea
with $q^a u_a \equiv 0 $, $\pi_{ab} u^b \equiv 0 \equiv \pi^a_a$, and $u^a u_a \equiv -1$; $\mu$, $p$, $q_a$, and $\pi_{ab}$ are the energy density, pressure, flux vector, and anisotropic stress tensor, respectively. Thus,
\bea
   & & \mu \equiv T_{ab} u^a u^b, \quad
       p \equiv {1 \over 3} T_{ab} h^{ab}, \quad
       q_a \equiv - T_{cd} u^c h^d_a,
   \nonumber \\
   & &
       \pi_{ab} \equiv T_{cd} h^c_a h^d_b - p h_{ab},
   \label{fluid-quantities}
\eea
where $h_{ab} \equiv g_{ab} + u_a u_b$ is the spatial-projection tensor. Using Eq.\ (\ref{Tab-MSF}), we obtain the following fluid quantities for the scalar field
\bea
   & & \hskip -.8cm
       {\mu \choose p}
       = {1 \over 2} \widetilde {\dot \phi}{}^2
       \pm V + {1 \choose - {1 \over 3}}
       {1 \over 2} h^{ab} \phi_{,a} \phi_{,b},
   \nonumber \\
   & & \hskip -.8cm
       q_a = - \widetilde {\dot \phi} h^b_a \phi_{,b}, \quad
       \pi_{ab} = h_a^c \phi_{,c} h_b^d \phi_{,d}
       - {1 \over 3} h_{ab} h^{cd} \phi_{,c} \phi_{,d},
   \label{fluid-MSF-cov}
\eea
where $\widetilde {\dot \phi} \equiv \phi_{,c} u^c$.
The equation of motion can be written as
\bea
   \widetilde {\ddot \phi}
       + \Theta \widetilde {\dot \phi}
       + V_{,\phi}
       - h_a^b \left( h^{ac} \phi_{,c} \right)_{;b}
       - h_a^b \phi_{,b} \widetilde {\dot u}{}^a
       = 0,
   \label{EOM-MSF-cov}
\eea
where $\Theta \equiv u^a_{\;\;;a}$ is the expansion scalar, and $\widetilde {\dot u}_a \equiv u_{a;b} u^b$ is the acceleration vector.

For a single-component fluid, the fluid quantities defined in Eqs.\ (\ref{Tab-fluid}) and (\ref{fluid-quantities}) are not independent; the four-vector $u_a$ and the flux vector $q_a$ share three degrees of freedom. The energy-frame condition $q_a \equiv 0$ implies $h_a^b \phi_{,b} = 0$, thus
\bea
   \phi_{,a} = - \widetilde {\dot \phi} u_a.
   \label{fluid-MSF-E-frame-u}
\eea
Consequently, the fluid quantities and the equation of motion simplify to
\bea
   & & \mu = {1 \over 2} \widetilde {\dot \phi}{}^2 + V, \quad
       p = {1 \over 2} \widetilde {\dot \phi}{}^2 - V, \quad
       \pi_{ab} = 0,
   \label{fluid-MSF-E-frame} \\
   & & \widetilde {\ddot \phi}
       + \Theta \widetilde {\dot \phi}
       + V_{,\phi}
       = 0.
   \label{EOM-MSF-E-frame}
\eea
However, for axions in the coherently oscillating phase, the energy-frame condition imposed on $q_a$ does not reduce to the condition in Eq.\ (\ref{fluid-MSF-E-frame-u}). That is, in the axion case, taking the time average of $q_i = - \langle \widetilde {\dot \phi} h^b_i \phi_{,b} \rangle \equiv 0$ does not lead to $h_i^b \phi_{,b} = 0$, which is also the case even without time averaging, see Eq.\ (\ref{Q_i}) below. Consequently, $\pi_{ab} \neq 0$ in the axion case. However, the anisotropic stress vanishes both at linear order in perturbations and in the weak-gravity and slow-motion limits, as considered in \cite{Hwang-Noh-2022-oscillation, PTA-2024}.

%
%
%
\section{Axion in post-Newtonian approximation}
                                   \label{sec:MSF-PN}

\subsection{Ansatz} 

For an axion in the coherently oscillating phase, we consider a massive scalar field with $V = {1 \over 2} {m^2 c^2 \over \hbar^2} \phi^2$. We adopt an {\it ansatz} \cite{Khmelnitsky-Rubakov-2014}
\bea
   \phi = A \cos{( \omega_c t + \theta )},
   \label{ansatz}
\eea
where $\omega_c \equiv m c^2/\hbar$ is the Compton angular frequency, and $A$ and $\theta$ are functions of spacetime. This ansatz can be compared with the Klein transformation \cite{Klein-1926} and the Madelung \cite{Madelung-1927} transformation
\bea
   \phi = {\hbar \over \sqrt{2m}}
       ( \psi e^{-i \omega_c t} + \psi^* e^{i \omega_c t} ), \quad
       \psi = \sqrt{\varrho \over m} e^{i m u/\hbar},
   \label{Madelung-ansatz}
\eea
respectively, with
\bea
   A = {\hbar \over m} \sqrt{2 \varrho}, \quad
       \theta = - {m \over \hbar} u,
   \label{A-theta}
\eea
where $\varrho (=m |\psi|^2)$ and $u$ can be identified as the mass density and the velocity potential, respectively, with ${\bf u} \equiv {1 \over a} \nabla u$ \cite{Hwang-Noh-axion-PN}. The requirement that $\psi$ be single-valued imposes the quantization condition 
\bea
   \oint_L m \nabla u \cdot d \vec \ell = nh,
\eea
where $L$ is an arbitrary closed loop on which $\varrho > 0$, and $n$ an integer \cite{Takabayasi-1952, Wallstrom-1994}.

\subsection{Cosmological post-Newtonian approximation} 

To 1PN order, we adopt the following metric convention in a spatially flat cosmological background \cite{Chandrasekhar-1965, Hwang-Noh-Puetzfeld-2008, Hwang-Noh-axion-PN}
\bea
   & & g_{00} = - \Big( 1 + 2 {\Phi \over c^2} \Big), \quad
       g_{0i} = - a {P_i \over c^3}, 
   \nonumber \\
   & &
       g_{ij} = a^2 \Big( 1 - 2 {\Psi \over c^2} \Big)
       \delta_{ij},
   \label{metric-pert}
\eea
where $x^0 = c t$, $a$ is the cosmic scale factor, and the spatial index of $P_i$ is raised and lowered using $\delta_{ij}$ and its inverse. In the 1PN expansion, we also need to retain terms of order $c^{-2}$ in $\Phi$. The inverse metric, connection, and the four-vector expanded to 1PN order are presented in Eqs.\ (B3)-(B7) of \cite{Hwang-Noh-axion-PN}.

The PN approximation provides a consistent expansion in terms of dimensionless parameters characterizing relativistic corrections to the Newtonian limit of Einstein's gravity; the dimensionless expansion parameters are $\Phi/c^2$, $GM/(Rc^2)$, $v^2/c^2$, $\Pi/c^2$, $p/(\varrho c^2)$, $\Pi_{ij}/(\varrho c^2)$, $(aH/kc)^2$, etc.; $H \equiv \dot a/a$. Here $M$, $R$, and $v$ are characteristic mass, physical radius, and peculiar speed of the system, and $k$ is the comoving wavenumber. The 1PN order is suppressed by a factor involving $c^{-2}$ relative to the Newtonian (0PN) order. For an axion the pressure $p$ can be of order $\varrho c^2$. The PN expansion developed for hydrodynamic fluids \cite{Chandrasekhar-1965, Hwang-Noh-Puetzfeld-2008} is extended here to the axion fluid using the ansatz in Eq.\ (\ref{ansatz}). A similar 1PN approximation for the axion fluid, based on the Klein and Madelung transformations in Eq.\ (\ref{Madelung-ansatz}) was presented in \cite{Hwang-Noh-axion-PN}. A new expansion parameter that arises in the axion case is $\sqrt{G \varrho}/\omega_c = \hbar \sqrt{G \varrho} /(m c^2)$ which is of order $\hbar H/(mc^2)$.

\subsection{Fluid quantities} 

We introduce
\bea
   \mu \equiv \varrho
       \left( c^2 + \Pi \right), \quad
       q_i \equiv {a \over c} Q_i, \quad
       \pi_{ij} \equiv a^2 \Pi_{ij},
   \label{fluid-PN}
\eea
with indices of $Q_i$ and $\Pi_{ij}$ raised and lowered using $\delta_{ij}$ and its inverse; $\varrho \Pi$ is the internal energy density, $Q_i$ the energy flux and $\Pi_{ij}$ the anisotropic stress. Equation (\ref{fluid-MSF-cov}) gives the axion fluid quantities. For $Q_i$, we have
\begin{widetext}
\bea
   & & Q_i = -{1 \over a} {m^2 \over \hbar^2} A^2 \bigg\{
       \Big\{ c^2 \Big( {\hbar \over m} \theta_{,i} + a v_i \Big)
       + a v_i \Big[ {3 \over 2} v^2 - 2 \Phi
       + 2 {\hbar \over m} \Big( \dot \theta
       + {1 \over a} \theta_{,j} v^j \Big) \Big]
       + {\hbar \over m} \theta_{,i} \Big[ {1 \over 2} v^2 - \Phi
       + {\hbar \over m} \Big( \dot \theta 
       + {1 \over a} \theta_{,j} v^j \Big) \Big]
       \Big\}
   \nonumber \\
   & & \qquad 
       \times {1 \over 2} \left[ 1
       - \cos{(2 \omega_c t + 2 \theta)} \right]
       + {\hbar^2 \over m^2}
       {A_{,i} \over A} \Big( {\dot A \over A}
       + {1 \over a} {A_{,j} \over A} v^j \Big)
       {1 \over 2} \left[ 1
       + \cos{(2 \omega_c t + 2 \theta)} \right]
   \nonumber \\
   & & \qquad
       - \Big\{ c^2 {\hbar \over m} {A_{,i} \over A}
       + {\hbar \over m} {A_{,i} \over A}
       \Big[ {1 \over 2} v^2 - \Phi
       + {\hbar \over m} \Big( \dot \theta 
       + {1 \over a} \theta_{,j} v^j \Big) \Big]
       + {\hbar \over m} \Big( {\dot A \over A}
       + {1 \over a} {A_{,j} \over A} v^j \Big)
       \Big( {\hbar \over m} \theta_{,i}
       + 2 a v_i \Big)
       \Big\} {1 \over 2} \sin{(2 \omega_c t + 2 \theta)}
       \bigg\}
   \label{Q_i}
\eea
with $v^2 \equiv v^i v_i$. As explained below Eq.\ (\ref{EOM-MSF-E-frame}), in the coherent oscillation stage, the energy-frame condition, $q_i \equiv 0$, is imposed on time average of $Q_i$. We take this frame condition in the following. This gives
\bea
   & & v_i = - {\hbar \over m a} \theta_{,i}
       + {1 \over c^2} \Big[
       {\hbar \over m a} \theta_{,i} \Big( - \Phi
       + {\hbar \over m} \dot \theta \Big) 
       - {\hbar^2 \over m^2 a} {A_{,i} \over A} 
       \Big( {\dot A \over A} + {1 \over a} {A_{,j} \over A} v^j \Big) \Big]
   \nonumber \\
   & & \qquad
       = {1 \over a} u_{,i}
       + {1 \over c^2} \Big[ 
       {1 \over a} u_{,i} ( \Phi + \dot u)
       - {\hbar^2 \over m^2 a}
       {\sqrt{\varrho}_{,i} \over \sqrt{\varrho}} 
       \Big( {\dot {\sqrt{\varrho}} \over \sqrt{\varrho}} 
       + {1 \over a} {\sqrt{\varrho}_{,j} \over \sqrt{\varrho}} v^j \Big) \Big].
   \label{fluid-1PN-v}
\eea
At 0PN order, this reduces to $v_i = {1 \over a} u_{,i} = - (\hbar / ma) \theta_{,i}$. For other fluid quantities, Eq.\ (\ref{fluid-MSF-cov}) gives
\bea
   & & {\mu \choose p}
       = {m^2 c^2 \over 2 \hbar^2} A^2 \bigg\{
       {1 \choose - \cos{(2 \omega_c t + 2 \theta)}}
       + {1 \over c^2} \Big\{{1 \choose 
       - {1 \over 3}} {\hbar^2 \over 2 m^2 a^2}
       {A^{,i} A_{,i} \over A^2}
       \left[ 1 + \cos{(2 \omega_c t + 2 \theta)} \right]
   \nonumber \\
   & & \qquad
       +
       \Big[ {1 \over 2} v^2 - \Phi
       + {\hbar \over m} \Big( \dot \theta
       + {1 \over a} \theta_{,i} v^i \Big) \Big]
       [ 1 - \cos{(2 \omega_c t + 2 \theta)} ]
       - {\hbar \over m} \Big( {\dot A \over A}
       + {1 \over a} {A_{,j} \over A} v^j \Big)
       \sin{(2 \omega_c t + 2 \theta)}
       \Big\} \bigg\},
   \nonumber \\
   & & \Pi_{ij}
       = {1 \over a^2} \Big( A_{,i} A_{,j}
       - {1 \over 3} \delta_{ij} A^{,k} A_{,k} \Big)
       {1 \over 2} [ 1 + \cos{(2 \omega_c t + 2 \theta)} ].
   \label{axion-fluid-A-theta}
\eea
In terms of $\varrho$ and $u$, we have
\bea
   & & {\mu \choose p}
       = \varrho c^2
       {1 \choose - \cos{(2 \omega_c t + 2 \theta)}}
       + {\hbar^2 \over 2 m^2 a^2}
       \bigg\{
       {1 \choose - {1 \over 3}}
       \sqrt{\varrho}^{,i} \sqrt{\varrho}_{,i}
       \left[ 1 + \cos{(2 \omega_c t + 2 \theta)} \right]
       - \sqrt{\varrho} \Delta \sqrt{\varrho}
       \left[ 1
       - \cos{(2 \omega_c t + 2 \theta)} \right]
       \bigg\}
   \nonumber \\
   & & 
       - {\hbar \over m} \sqrt{\varrho} \Big(
       \dot {\sqrt{\varrho}}
       + {1 \over a} \sqrt{\varrho}_{,j} v^j \Big)
       \sin{(2 \omega_c t + 2 \theta)}, \quad
       \Pi_{ij}
       = {\hbar^2 \over m^2 a^2} \Big(
       \sqrt{\varrho}_{,i} \sqrt{\varrho}_{,j}
       - {1 \over 3} \delta_{ij}
       \sqrt{\varrho}^{,k} \sqrt{\varrho}_{,k} \Big)
       [ 1 + \cos{(2 \omega_c t + 2 \theta)} ],
   \label{fluid-1PN-Pi}
\eea
where we have used the conservation equations in (\ref{axion-EOM-dot-A}) and (\ref{axion-EOM-dot-theta}) below. Although these contribute 0PN order in the fluid formulation of conservation equations, they are sufficient for deriving Einstein's equations to 1PN order, see below. By taking time-average, we have
\bea
   {\mu \choose p}
       = \varrho c^2
       {1 \choose 0}
       + {\hbar^2 \over 2 m^2 a^2}
       \bigg[
       {1 \choose - {1 \over 3}}
       \sqrt{\varrho}^{,i} \sqrt{\varrho}_{,i}
       - \sqrt{\varrho} \Delta \sqrt{\varrho}
       \bigg], \quad
       \Pi_{ij}
       = {\hbar^2 \over m^2 a^2}
       \Big( \sqrt{\varrho}_{,i} \sqrt{\varrho}_{,j}
       - {1 \over 3} \delta_{ij}
       \sqrt{\varrho}^{,k} \sqrt{\varrho}_{,k} \Big).
   \label{fluid-0PN}
\eea
The corresponding 1PN order expressions are given in Eq.\ (B44) of \cite{Hwang-Noh-axion-PN}.

\subsection{Conservation equations}

With time average, the sine and cosine parts of the equation of motion in Eq.\ (\ref{EOM-MSF}) give, respectively,
\bea
   & & 2 {\dot A \over A}
       + 3 H
       - {\hbar \over m} {1 \over a^2} \Big( 2 {A^{,i} \over A} \theta_{,i}
       + \Delta \theta \Big)
       + {1 \over c^2} \bigg[
       {\hbar \over m} \Big( \ddot \theta + 3 H \dot \theta
       + 2 {\dot A \over A} \dot \theta \Big)
       - \dot \Phi - 3 \dot \Psi
       - 6 H \Phi - 4 {\dot A \over A} \Phi
       + {\hbar \over m} {1 \over a^2} (\Psi - \Phi)^{,i} \theta_{,i}
   \nonumber \\
   & & \qquad
       + {1 \over a}
       \Big( P^i_{\;\;,i} + 2 {A^{,i} \over A} P_i \Big)
       - {\hbar \over m} {2 \over a^2} \Psi \Big( \Delta \theta
       + 2 {A^{,i} \over A} \theta_{,i} \Big) \bigg]
       = 0,
   \label{axion-EOM-dot-A} \\
   & & \Phi - {\hbar \over m} \dot \theta
       + {\hbar^2 \over 2 m^2 a^2} \Big( \theta^{,i} \theta_{,i}
       - {\Delta A \over A} \Big)
       + {1 \over c^2} \bigg[
       {\hbar^2 \over 2 m^2} \Big(
       {\ddot A \over A} + 3 H {\dot A \over A} - \dot \theta^2 \Big)
       - 2 \Phi^2
       + 2 {\hbar \over m} \dot \theta \Phi
       - {\hbar^2 \over 2 m^2 a^2} \left( \Phi - \Psi \right)^{,i}
       {A_{,i} \over A}
   \nonumber \\
   & & \qquad
       - {\hbar \over m a} P^i \theta_{,i}
       + {\hbar^2 \over m^2 a^2} \Psi
       \Big( \theta^{,i} \theta_{,i} - {\Delta A \over A} \Big)
       \bigg] = 0.
   \label{axion-EOM-dot-theta}
\eea
In terms of $\varrho$ and $u$ defined in Eq.\ (\ref{A-theta}), Eqs.\ (\ref{axion-EOM-dot-A}) and (\ref{axion-EOM-dot-theta}) can be written as
\bea
   & & \dot \varrho + 3 H \varrho
       + {1 \over a^2} \left( \varrho u^{,i} \right)_{,i}
   \nonumber \\
   & & \qquad
       + {1 \over c^2} \Big[
       - ( \varrho \dot u )^{\displaystyle{\cdot}}
       - 3 H \varrho \dot u
       + 2 \left( \Phi + \Psi \right)
       {1 \over a^2} ( \varrho u^{,i} )_{,i}
       + {1 \over a} ( \varrho P^i )_{,i}
       - \varrho ( \dot \Phi + 3 \dot \Psi )
       + {1 \over a^2} \varrho \left( \Phi - \Psi \right)^{,i} u_{,i}
       \Big]
       = 0,
   \label{E-conservation-1PN-axion} \\
   & & \dot u + {1 \over 2 a^2} u^{,i} u_{,i}
       + \Phi - {\hbar^2 \over 2 m^2 a^2}
       {\Delta \sqrt{\varrho} \over \sqrt{\varrho}}
       + {1 \over c^2} \bigg\{ - {1 \over 2} \dot u^2
       + \left( \Phi + \Psi \right)
       {1 \over a^2} u^{,i} u_{,i}
       + {1 \over a} P^i u_{,i}
   \nonumber \\
   & & \qquad
       + {\hbar^2 \over 2 m^2} \Big[
       {\ddot {\sqrt{\varrho}} \over \sqrt{\varrho}}
       + 3 H {\dot {\sqrt{\varrho}} \over \sqrt{\varrho}}
       - 2 \left( \Phi + \Psi \right)
       {1 \over a^2} {\Delta \sqrt{\varrho} \over \sqrt{\varrho}}
       - {1 \over a^2} \left( \Phi - \Psi \right)^{,i}
       {\sqrt{\varrho}_{,i} \over \sqrt{\varrho}}
       \Big] \bigg\}
       = 0.
   \label{Mom-conservation-1PN-axion}
\eea
These conservation equations were previously derived in \cite{Hwang-Noh-axion-PN} using the Klein-Madelung transformation ansatz in Eq.\ (\ref{Madelung-ansatz}). Here we obtain the same equations using the oscillatory ansatz in Eq.\ (\ref{ansatz}).

\subsection{Einstein's equation}

With time average, the $R^0_0$, $R^0_i$, and $R^i_j$ components of Einstein's equations give, respectively, \cite{Hwang-Noh-axion-PN}
\bea
   & & {1 \over c^2} \Big[ {\Delta \over a^2} \Phi
       - 4 \pi G \left( \varrho - \varrho_b \right) \Big]
       + {1 \over c^4} \bigg\{
       3 \Big[ \ddot \Psi + H ( \dot \Phi + 2 \dot \Psi )
       + 2 {\ddot a \over a} \Phi \Big]
       - {1 \over a^2} \left[ 2 ( \Phi - \Psi ) \Delta \Phi
       + ( \Phi + \Psi )^{,i} \Phi_{,i} \right]
   \nonumber \\
   & & \qquad
       - {1 \over a^2} ( a P^i_{\;\;,i} )^{\displaystyle{\cdot}}
       - 4 \pi G \left[ \varrho \Pi - \varrho_b \Pi_b
       + 2 \varrho v^2
       + 3 \left( p - p_b \right) \right] \bigg\} = 0,
   \label{PN-1} \\
   & & 
       {1 \over c^3} \Big[ - ( \dot \Psi + H \Phi )_{,i}
       + {1 \over 4 a} ( P^k_{\;\;,ki} - \Delta P_i )
       - 4 \pi G a \Big( \varrho + {p \over c^2} \Big) v_i \Big]
       = 0,
   \label{PN-2} \\
   & & 
       {1 \over c^2} \Big\{ \Big[
       {\Delta \over a^2} \Psi
       - 4 \pi G \left( \varrho - \varrho_b \right) \Big]
       \delta^i_j
       + {1 \over a^2} ( \Psi - \Phi )^{,i}_{\;\; j} \Big\}
       = {4 \pi G \over c^4} \big\{
       2 \varrho v^i v_j + 2 \Pi^i_j
       + \left[ \varrho \Pi - \varrho_b \Pi_b
       - ( p - p_b ) \right] \delta^i_j \big\},
   \label{PN-3}
\eea
\end{widetext}
where the background Friedmann equations have been subtracted and the index $b$ denotes the homogeneous background. The left-hand sides of these equations are expanded up to 1PN order; the right-hand side of Eq.\ (\ref{PN-3}) is of 2PN order and therefore cannot be determined reliably at the order considered here. Thus, only the conservation equations and Eq.\ (\ref{PN-1}) contain consistent 1PN-order corrections. Notice that we kept $p/c^2$ term in Eq.\ (\ref{PN-2}) as the term can be of order $1$ for the axion.

At the background level, we have \cite{Hwang-Noh-axion-PN}
\bea
   & & {\ddot a \over a} = - {4 \pi G \over 3} \Big[
       \varrho_b \Big( 1 + {\Pi_b \over c^2} \Big)
       + 3 {p_b \over c^2} \Big]
       + {\Lambda c^2 \over 3}, 
   \nonumber \\
   & & 
       {\dot a^2 \over a^2} = {8 \pi G \over 3} \varrho_b
       \Big( 1 + {\Pi_b \over c^2} \Big)
       + {\Lambda c^2 \over 3},
   \label{BG-eqs}
\eea
where $\Lambda$ is the cosmological constant.

At 0PN order, Eqs.\ (\ref{PN-1}) and (\ref{PN-3}) give
\bea
   \Psi = \Phi, \quad
       {\Delta \over a^2} \Psi
       = 4 \pi G \left( \varrho - \varrho_b \right),
   \label{0PN-eqs}
\eea
where the latter is the same as Eq.\ (\ref{PN-1}) at 0PN order. Taking the divergence, Eq.\ (\ref{PN-2}) gives
\bea
   {\Delta \over a^2} ( \dot \Psi + H \Phi ) 
       = - {4 \pi G \over a} \nabla \cdot 
       \Big[ \Big( \varrho + {p \over c^2} \Big) {\bf v} \Big].
   \label{1PN-Psi-eq}
\eea
Here, we have not imposed the temporal gauge condition, even at 1PN order.

%
%
%
\section{Applications}
                                     \label{sec:application}

\subsection{Identification of isotropic and anisotropic stresses}

To 0PN order, in terms of $v_i$, Eqs.\ (\ref{E-conservation-1PN-axion}) and (\ref{Mom-conservation-1PN-axion}) give
\bea
   & & \hskip -.5cm
       {1 \over a^3} ( a^3 \varrho )^{\displaystyle{\cdot}}
       + {1 \over a}  (\varrho v^i)_{,i} = 0,
   \nonumber \\
   & & \hskip -.5cm
       {1 \over a} ( a v_i )^{\displaystyle{\cdot}}
       + {1 \over a} v_{i,j} v^j + {1 \over a} \Phi_{,i} 
       - {\hbar^2 \over 2 m^2 a^3}
       \Big( {\Delta \sqrt{\varrho} \over \sqrt{\varrho}} \Big)_{,i}
       = 0.
   \label{conserv-0PN-axion}
\eea
The continuity equation is the same as that of a general fluid. Using the time-averaged stresses
\bea
   & & p = - {\hbar^2 \over 2 m^2 a^2}
       \Big( \sqrt{\varrho} \Delta \sqrt{\varrho}
       + {1 \over 3} \sqrt{\varrho}^{,i} \sqrt{\varrho}_{,i} \Big),
   \nonumber \\
   & &
       \Pi_{ij}
       = {\hbar^2 \over m^2 a^2} \Big(
       \sqrt{\varrho}_{,i} \sqrt{\varrho}_{,j}
       - {1 \over 3} \delta_{ij}
       \sqrt{\varrho}^{,k} \sqrt{\varrho}_{,k} \Big),
   \label{axion-stress-0PN}
\eea
in Eq.\ (\ref{fluid-0PN}), we have
\bea
   {1 \over a} ( a v_i )^{\displaystyle{\cdot}}
       + {1 \over a} v_{i,j} v^j + {1 \over a} \Phi_{,i} 
       + {1 \over a \varrho} ( p \delta_i^j + \Pi_i^j )_{,j}
       = 0,
   \label{mom-conserv-fluid}
\eea
which is the Newtonian-order momentum conservation equation for a general fluid. Here, we have $\varrho = m|\psi|^2$. Although the relations in Eq.\ (\ref{axion-stress-0PN}) were previously derived to 1PN order \cite{Hwang-Noh-axion-PN}, here we clarify an important point concerning their identification.

Our pressure and anisotropic stress in Eq.\ (\ref{axion-stress-0PN}) are {\it different} from those suggested in Eq.\ (A.2) of \cite{Takabayasi-1952}
\bea
   p \delta_{ij} + \Pi_{ij} = - {\hbar^2 \over 4 m^2 a^2}
       \varrho \nabla_i \nabla_j \ln{\varrho}.
   \label{Takaya}
\eea
Requiring $\Pi^i_i \equiv 0$, this identification uniquely determines the pressure and anisotropic stress as 
\bea
   & & p = - {\hbar^2 \over 12 m^2 a^2} 
       \varrho \Delta \ln{\varrho}, 
   \nonumber \\
   & &
       \Pi_{ij} = - {\hbar^2 \over 4 m^2 a^2}
       \varrho \left( \nabla_i \nabla_j
       - {1 \over 3} \delta_{ij} \Delta \right) \ln{\varrho}.
   \label{axion-stress}
\eea
This identification of the pressure and stress, which we regard as incorrect, has been widely adopted in the literature  \cite{Wilhelm-1970, Wyatt-2000, Barcelo-2005} following \cite{Takabayasi-1952}. The correct expressions in Eq.\ (\ref{axion-stress-0PN}) were also noticed previously, without explaining the reason \cite{Wong-1976}. In fact, comparing Eq.\ (\ref{conserv-0PN-axion}) with Eq.\ (\ref{mom-conserv-fluid}) does not lead to a unique decomposition; an arbitrary symmetric tensor $A_{ij}$ satisfying $A^j_{i,j} = 0$ can be added to Eq.\ (\ref{Takaya}) without changing the momentum conservation equation. In contrast, our fluid quantities are uniquely determined by decomposing the energy-momentum tensor with respect to the observer's velocity four-vector. Since these are physical quantities measured by the observer, they cannot be arbitrarily redefined by adding a divergence-free tensor. This distinction was also discussed in \cite{Holland-1993}, although the correct identification was not established there.

\subsection{Quantum nature of the stress}

The stress, including the pressure and anisotropic stress identified above, will be referred to as the quantum stress. To 0PN order applying the Klein transformation in Eq.\ (\ref{Madelung-ansatz}) to Eq.\ (\ref{EOM-MSF}) for a massive scalar field gives the Schr\"odinger equation \cite{Hwang-Noh-axion-PN}
\bea
   i \hbar \Big( \dot \psi + {3 \over 2} H \psi \Big)
       = - {\hbar^2 \over 2m} {\Delta \over a^2} \psi
       + m \Phi \psi.
   \label{S-eq}
\eea
Using the Madelung transformation in Eq.\ (\ref{Madelung-ansatz}), the Schr\"odinger equation can be transformed into Madelung's hydrodynamic equations, which coincide with the axion hydrodynamic equations because both formulations are derived from the Klein-Gordon equation. The momentum conservation equation contains characteristic pressure and stress terms proportional to $\hbar^2$. Through a transformation similar to the Madelung transformation, with $S \equiv mu$, Bohm showed that the Schr\"odinger equation leads to the continuity and Hamilton-Jacobi equations, the latter containing a 'quantum potential' $Q$, which distinguishes it from the classical Hamilton-Jacobi equation \cite{Bohm-1952}. The quantum potential is related to our quantum stress through $Q_{,i}/m = (p \delta^j_i + \Pi^j_i )_{,j}/\varrho$. Bohm showed that characteristic features of quantum mechanics, including the uncertainty principle, interference, and quantum tunneling, are encoded in the $Q$ term, and that the classical limit is recovered by neglecting it. Therefore, we refer to the pressure and anisotropic stress in the axion and Madelung hydrodynamics collectively as the quantum stress.

\subsection{Quantum stress and instability}

In this subsection we use the time-averaged fluid quantities and metric. The equation of motion leads to the conservation equations in Eqs.\ (\ref{E-conservation-1PN-axion}) and (\ref{Mom-conservation-1PN-axion}). We set $u \rightarrow u + \delta u$, $\varrho \rightarrow \varrho + \delta \varrho$, and $\delta \varrho \equiv \varrho \delta$. At the background level, we have
\bea
   \dot \varrho + 3 H \varrho = 0, \quad
       \dot u = {3 \hbar^2 \over 8 m^2} \Lambda,
\eea
where the second equation is valid to 1PN order and follows from
\bea 
   {\hbar^2 \over 2 m^2 c^2} \Big(
       {\ddot {\sqrt{\varrho}} \over \sqrt{\varrho}}
       + 3 H {\dot {\sqrt{\varrho}} \over \sqrt{\varrho}} \Big)
       = - {3 \hbar^2 \over 8 m^2} \Lambda.
   \label{u-Lambda}
\eea
At the background level, we have $H^2 \sim G \varrho \sim \Lambda c^2$, and a dimensionless combination $\hbar H/(m c^2)$ enters at one PN order higher in the PN expansion. To linear perturbation order, we have
\bea
   & & \hskip -.8cm 
       \dot \delta + {\Delta \over a^2} \delta u
       = {1 \over c^2} \Big[ 3 \dot \Psi
       - {1 \over a} P^i_{\;\;,i}
       + {\hbar^2 \Delta \over 4 m^2 a^2}
       ( \dot \delta - 2 H \delta ) \Big],
   \label{E-conserv-linear} \\
   & & \hskip -.8cm 
       \delta \dot u + \Phi
       - {\hbar^2 \Delta \over 4 m^2 a^2} \delta
       = - {\hbar^2 \over 4 m^2 c^2} \ddot \delta.
   \label{Mom-conserv-linear}
\eea

Combining Eqs.\ (\ref{E-conserv-linear}), (\ref{Mom-conserv-linear}) and (\ref{PN-1}), we can derive
\bea
   & & \ddot \delta + 2 {\dot a \over a} \dot \delta
       - 4 \pi G \varrho \delta
       + {\hbar^2 \Delta^2 \over 4 m^2 a^4} \delta
   \nonumber \\
   & & \qquad
       + {1 \over c^2} \bigg\{
       {12 \pi G \varrho a^2 \over \Delta}
       \Big[ {\dot a \over a} \dot \delta
       + \Big( 2 {\ddot a \over a}
       - {\dot a^2 \over a^2} \Big) \delta \Big]
   \nonumber \\
   & & \qquad
       + {\hbar^2 \Delta \over 2 m^2 a^2} \Big(
       3 {\dot a \over a} \dot \delta
       + {\hbar^2 \Delta^2 \over 4 m^2 a^4} \delta \Big)
       \bigg\}
       = 0.
   \label{ddot-delta-eq-axion}
\eea
This is a closed form evolution equation for the axion density perturbation, including 1PN corrections \cite{Hwang-Noh-axion-PN}. The terms proportional to $\hbar^2/m^2$ represent the characteristic quantum-stress contributions of the axion. A comparison with the corresponding evolution equation for a zero-pressure fluid is given in \cite{Hwang-Noh-axion-PN}. 

By setting the coefficients of $\delta$ to zero and using $\Delta \rightarrow - k^2$, we have the Jeans wavenumber \cite{Hwang-Noh-axion-PN}
\bea
   {k_{\rm J} \over a}
       = 2 \sqrt{\sqrt{\pi G \varrho} m \over \hbar }
       \bigg[ 1 - \Big( 1 - {1 \over 2 \Omega} \Big)
       {\sqrt{\pi G \varrho} \hbar \over m c^2} \bigg],
   \label{k-Jeans-axion}
\eea
where $\Omega \equiv 8 \pi G \varrho/(3 H^2)$. We emphasize that Eqs.\ (\ref{ddot-delta-eq-axion}) and (\ref{k-Jeans-axion}) are derived without imposing the temporal gauge condition, and therefore gauge-invariant under 1PN-order gauge transformations. To 1PN order, the PN gauge condition is imposed on $P^i_{\;\;,i}$ \cite{Hwang-Noh-Puetzfeld-2008}, and in deriving Eq.\ (\ref{ddot-delta-eq-axion}) this gauge dependent term cancels out.

\subsection{Quantum oscillation}

We adopt the transverse-shear gauge \cite{Hwang-Noh-Puetzfeld-2008}, setting $P^i_{\;\;,i} \equiv 0$, which closely resembles the zero-shear gauge in perturbation theory. In the PN expansion, the temporal gauge condition differs from that in cosmological perturbation theory; see Sec.\ 6 in \cite{Hwang-Noh-Puetzfeld-2008}. We now consider the oscillating pressure. Neglecting nonlinear terms, Eq.\ (\ref{PN-1}) gives
\bea
   & & {\Delta \over a^2} \Phi
       - 4 \pi G \delta \Big[
       \varrho \Big( 1 + {\Pi \over c^2} \Big)
       + {3 p \over c^2} \Big]
   \nonumber \\
   & & \qquad
       = - {3 \over c^2} \big[ \ddot \Psi
       + 3 H \dot \Psi
       + 2 ( \dot H + H^2 ) \Psi \big].
   \label{PN-1a}
\eea
To derive an evolution equation for $\Psi$, we need the 1PN order of the Poisson equation in Eq.\ (\ref{PN-3}). Since Eq.\ (\ref{PN-3}) is already expanded to 1PN order, obtaining this correction requires extending the expansion to 2PN order. It turns out that, at linear order in the perturbations, the connection, curvatures and four-vector expanded to 1PN order in Eqs.\ (B4)-(B7) of \cite{Hwang-Noh-axion-PN} are sufficient to derive the required corrections. The $R^i_j$ equation, expanded to 2PN order and keeping only linear order perturbations, gives $\Psi = \Phi$ even to 1PN order, and
\bea
   & & {\Delta \over a^2} \Phi
       - 4 \pi G \delta \Big[
       \varrho \Big( 1 + {\Pi \over c^2} \Big)
       - {p \over c^2} \Big]
   \nonumber \\
   & & \qquad
       = {1 \over c^2} \big[ \ddot \Psi
       + 7 H \dot \Psi
       + 2 ( \dot H + 3 H^2 ) \Psi \big].
   \label{PN-3a}
\eea
Combining Eqs.\ (\ref{PN-1a}) and (\ref{PN-3a}), we have
\bea
   & & {\Delta \over a^2} \Phi
       - {3 \over c^2} H ( \dot \Psi + H \Psi )
       = 4 \pi G \delta \Big[
       \varrho \Big( 1 + {\Pi \over c^2} \Big) \Big],
   \label{Poisson-eq} \\
   & & {1 \over a^3} [ a^2 ( a \Psi
       )^{\displaystyle{\cdot}}
       ]^{\displaystyle{\cdot}}
       = 4 \pi G \delta p - \dot H \Psi.
   \label{ddot-Psi-eq}
\eea
The second equation coincides with Eq.\ (17) of \cite{Hwang-Noh-2022-oscillation}, which was derived using linear-order cosmological perturbation theory. Equations (\ref{PN-1a})-(\ref{ddot-Psi-eq}) show that the Poisson equation is obtained at 0PN order, whereas the $\ddot \Psi$-equation appears as a 1PN correction. A consistent derivation of the latter equation requires 2PN expansion in the field equations.

Using the time-dependent pressure obtained in Eq.\ (\ref{fluid-1PN-Pi}) without taking the time average, Eq.\ (\ref{ddot-Psi-eq}) gives, in the static background,
\bea
   \ddot \Psi = 4 \pi G \delta p
       = - 4 \pi G \varrho c^2 \cos{(2 \omega_c t + 2 \theta)}.
   \label{ddot-Psi-eq-static}
\eea
From Eq.\ (\ref{A-theta}), we have $\theta = - m u /\hbar$ with ${\bf u} \equiv {1 \over a} \nabla u = {\bf v}$ to 0PN order, see Eq.\ (\ref{fluid-1PN-v}). We decompose $u = u_b + \delta u$. Using Eq.\ (\ref{u-Lambda}) at the background level and (\ref{Mom-conservation-1PN-axion}) to 0PN order, we have
\bea
   - {m \over \hbar} u_b = \omega_b t + \omega_0, \quad
       - {m \over \hbar} \delta u = \delta \omega t + \delta \omega_0,
\eea
where $\omega_0$, $\delta \omega_0$ are constants, and $\omega_b / \omega_c = - 3 \hbar^2 \Lambda / (8 m^2 c^2) = - {3 \over 8} (\lambdabar_c/\lambda_\Lambda)^2$ with $\lambdabar_c \equiv \hbar/(mc)$ and $\lambda_\Lambda \equiv 1/\sqrt{\Lambda}$. The perturbation-induced frequency shift is given by
\bea
   {\delta \omega \over \omega_c} 
       = {1 \over c^2} \Big( {1 \over 2} {\bf v}^2 + \Phi
       - {\hbar^2 \over 2 m^2} {\Delta \sqrt{\varrho} 
       \over \sqrt{\varrho}} \Big),
\eea
where we have assumed that the background is static, with temporally constant ${\bf v}$, $\Phi$ and $\varrho$. The three terms in $\delta \omega$ represent the contributions to the frequency (or energy) shift induced by the phase perturbation $\delta \theta$ (or, equivalently, the perturbation $\delta u$), arising from the velocity (special relativistic), gravity (general relativistic), and quantum stress, respectively \cite{PTA-2024}.


\section{Discussion}
                                   \label{sec:Discussion}

We presented a post-Newtonian hydrodynamic formulation of the axion during its coherently oscillating phase, which is equivalent to the Madelung fluid formulation. Compared with our previous work on the subject \cite{Hwang-Noh-axion-PN}, we adopted a different ansatz in Eq.\ (\ref{ansatz}) which simplifies the calculation, and presented the fluid quantities without time-averaging. The oscillating gravitational potential in Eq.\ (\ref{ddot-Psi-eq-static}) was previously derived in \cite{Khmelnitsky-Rubakov-2014, Hwang-Noh-2022-oscillation, PTA-2024}, using the linear perturbation theory \cite{Hwang-Noh-2022-oscillation}, and the weak-gravity and slow-motion approximation while retaining fully nonlinear matter dynamics \cite{PTA-2024}. Here, we derived the same result using the PN approximation. Compared with relativistic perturbation theory, the PN approximation can handle weakly relativistic but fully nonlinear systems, whereas the perturbation theory describes weakly nonlinear but fully relativistic systems. 

Although the oscillating pressure and gravitational potential are purely relativistic effects that cannot be described in a Newtonian framework, the resulting gravitational potential oscillation appears at Newtonian order. The potential $\Psi$ appearing in $g_{ij}$ is of the same order as the Newtonian potential $\Phi$ appearing in $g_{00}$, although $\Psi$ is regarded as a post-Newtonian potential in the PN expansion \cite{Chandrasekhar-1965}. In this sense, Eq.\ (\ref{ddot-Psi-eq-static}) cannot be obtained within a Newtonian (0PN) analysis, even though the equation is of Newtonian (0PN) order when $p \sim \varrho c^2$. That is, the effect is relativistic in origin, but Newtonian in order. A similar case appears in gravitational lensing: when $\Psi = \Phi$, the spatial curvature potential $\Psi$ (a 1PN potential) contributes an additional factor of two to the gravitational lensing effect in Einstein's gravity compared with the Newtonian prediction \cite{Jaki-1978, Einstein-1911, Einstein-1915}.

%
%
%
\section*{Acknowledgments}

\vskip -.5cm
H.N.\ was supported by the National Research Foundation (NRF) of Korea funded by the Korean Government (No.\ RS-2024-00333721). D.J.\ was supported by NSF grant AST-2407298 at PSU, as well as by a KIAS
Individual Grant, PG088301. J.H.\ was supported by IBS under the project code, IBS-R018-D1.

%
%


\end{document}